\documentclass[aps,prl,reprint,amsmath,amssymb,groupedaddress,floatfix]{revtex4-2}
\usepackage[T1]{fontenc}
\usepackage{lmodern}
\usepackage{graphicx,tikz}
\definecolor{ink}{RGB}{13,62,108}
\definecolor{sea}{RGB}{0,91,144}
\definecolor{fire}{RGB}{158,53,12}
\definecolor{leaf}{RGB}{0,106,73}
\definecolor{plum}{RGB}{107,53,139}
\usepackage[colorlinks=true,allcolors=ink,
 pdfauthor={G. Baris Bagci and Thomas Oikonomou},
 pdftitle={Information Causality with Any Fixed Number of Copies Allows Unbounded Violations of Quantum Bell Bounds}]{hyperref}
\newcommand{\av}{\mathbb E}
\newcommand{\norm}[1]{\lVert #1\rVert}
\newcommand{\linkdoi}[2]{\href{https://doi.org/#1}{#2}}
\newcommand{\arx}[1]{\href{https://arxiv.org/abs/#1}{arXiv:#1}}
\newcommand{\lead}[1]{\par\textit{#1.}---}
\begin{document}
\title{Information Causality with Any Fixed Number of Copies\texorpdfstring{\\}{ }Allows Unbounded Violations of Quantum Bell Bounds}
\author{G. Baris Bagci}
\affiliation{Department of Physics, Mersin University, 33343 Mersin, Turkey}
\author{Thomas Oikonomou}
\email[Corresponding author, ]{thomas.oikonomou1@gmail.com}
\affiliation{Institute of Nanoscience and Nanotechnology, National Center for Scientific Research \textquotedblleft Demokritos\textquotedblright, 15341 Agia Paraskevi, Athens, Greece}
\begin{abstract}
Information causality (IC) recovers the quantum bound in the simplest Bell test. For unbiased binary outcomes, second-order tests with arbitrarily weak signals detect every source violating single-copy IC. Yet for any fixed copy limit, a source can pass every adaptive IC test and exceed the quantum winning bias by an arbitrarily large factor. In the \(n\)-bit inner product game the largest bias IC allows scales as \(1/\sqrt n\) for up to \(\lfloor\sqrt n\rfloor\) copies. With exponentially many independent copies, its ratio to the quantum bound \(2^{-n/2}\) grows at least linearly in \(n\).
\end{abstract}
\maketitle

Two distant parties receive independent random six-bit strings. To win, their answers must agree if the number of positions with a 1 in both strings is even and disagree otherwise. Without communication the classical and quantum maxima are both \(56.25\%\). Can two pairs from a source winning \(57.5\%\) violate information causality?

Bell's theorem and the Clauser--Horne--Shimony--Holt (CHSH) inequality exposed the limits of local explanations of quantum correlations \cite{Bell,CHSH}. Tsirelson's bound and the Popescu--Rohrlich example raised a further question \cite{Cirelson,PR}. Why does nature stop at \(2\sqrt2\) in CHSH when a value of four still forbids faster-than-light communication?

Two proposals in 2009 addressed this question at different scales. Information causality (IC) says that one communicated bit can reveal at most one bit in total about independent database entries, even with shared correlations \cite{IC}. Macroscopic locality (ML) requires a local model for detector count fluctuations in large ensembles \cite{NW}. Its covariance condition selects the first level \(Q_1\) of the Navascu\'es--Pironio--Ac\'in hierarchy \cite{NPA}.

The CHSH bound was recovered with one pair and a noisy channel \cite{MP}. Correlated databases and weak signals yielded sharper constraints \cite{GBPM,JGM}. The quantum CHSH correlator boundary \cite{Tsirelson,Landau,Masanes} was recovered in Ref.~\cite{GM}. For two binary measurements per party the full second-order test on one copy gives ML \cite{PB}. Yet some ML sources violate IC at finite signal strength \cite{GM,CSS,DBB,CP}.

With several pairs, each party may choose the next pair and its setting from its earlier outcomes. Such an adaptive test is a one-pair test on an effective source, called a wiring, whose settings are these local rules and whose outcomes are strings. For families closed under wirings, single-copy IC suffices (Observation~4 and Proposition~5 of Ref.~\cite{PB}).

In Ref.~\cite{PW}, IC was proved by contraction for one copy (Theorem~1) and arbitrarily many copies (Theorem~2), including mixtures with local sources (Theorem~3). The postquantum example [their Eq.~(4)] obeys IC for any number of copies and satisfies ML. Its correlators admit a quantum model \cite{NW,Tsirelson}, but its full statistics do not.

For binary outcomes this contraction criterion implies ML, as shown below. It certifies IC in the opening game for the symmetric family only up to \(56.25\%\). Here a \(57.5\%\) source with unbiased outcomes and correlators proportional to the game matrix passes every two-copy IC test, although \emph{its correlators alone} exclude a quantum model.

The game uses one pair, that is, one copy of the source. In IC tests both parties can adapt the choice of pair and setting to earlier outcomes.

\lead{A separation for every copy limit}
In the inner product game \cite{AS} each party has \(k=2^n\) settings. For independent uniform \(n\)-bit inputs \(x,y\), the output signs must multiply to \(H_{xy}=(-1)^{x\cdot y}\), with the inner product taken modulo two. For \(C_{xy}=\langle AB\rangle_{xy}\) the winning bias is a Bell expression,
\begin{equation}
 \beta=2P_{\rm win}-1=k^{-2}\sum_{x,y}H_{xy}C_{xy}.
 \label{game}
\end{equation}
Let \(\beta_c^*(n)\) be the supremum of \(\beta\) over binary nonsignaling sources passing every generalized IC test with at most \(c\) independent copies. For \(n\ge2\) and \(1\le c\le\lfloor\sqrt n\rfloor\) we find
\begin{equation}
 \frac{1}{4\sqrt n}\le\beta_c^*(n)\le\frac{1}{\sqrt{n+2}},\qquad
 \beta_{\rm Q}^{\max}(n)=2^{-n/2}.
 \label{scaling}
\end{equation}
Both quantum theory and ML give unit vectors with \(C_{xy}=u_x\cdot v_y\) \cite{NW,Tsirelson}. Since \(H^{\mathsf T}H=k\mathbb I\), the mean squared length of \(\sum_yH_{xy}v_y\) over \(x\) is \(k\). Cauchy--Schwarz bounds \(\beta\) by \(1/\sqrt k\) \cite{AS}. Orthonormal \(v_y\) and \(u_x=k^{-1/2}\sum_yH_{xy}v_y\) attain this bound. For even \(n\) a local strategy suffices (see End Matter).

The bias ratio diverges for fixed \(c\), and even for \(c=o(n2^{n/2})\), as shown below.

\lead{What the message pays for}
In generalized IC \cite{JGM,PB}, Alice holds \(N\) symbols \(R=(R_0,\ldots,R_{N-1})\) with any joint law. She chooses unused pairs and settings adaptively using \(R\) and her earlier outcomes, then sends a classical message \(Z\) with arbitrary channel law \(\mathsf T(z|R,A)\). Here \(A\) records her signs by pair label. Given \(Z=z\) and an independent request \(j\), Bob chooses his own adaptive order and settings and records his signs \(B_j\).

Finite alphabets and lengths are unrestricted. Unused pairs can be measured and ignored. For deterministic rules the parties' choices are recoverable from \(R,A\) and \(j,Z,B_j\), respectively. Keeping Bob's record can only improve on a decoded answer. IC requires
\begin{equation}
 \Lambda=I(R,A:Z)-\sum_{j=0}^{N-1}I(R_j:Z,B_j\mid R_{<j})\ge0.
 \label{IC}
\end{equation}
Here \(I\) is Shannon mutual information in nats. The prefix \(R_{<j}\) accounts for database correlations. Bob never receives it.

Deterministic measurement rules suffice \cite{PB}. For random choices the channel input \(U\) includes Alice's settings and order along with \(R,A\). Let \(\Omega\) collect the independent seeds for choosing measurements. Since \(Z\) is drawn from \(U\), \(I(U:Z)=I(\Omega:Z)+I(U:Z\mid\Omega)\). Revealing \(\Omega\) to Bob cannot reduce his gains. As \(\Omega\) is independent of \(R\), the margin is at least the average for fixed seeds.

Consider independent copies of an unbiased source
\begin{equation}
 P(a,b|x,y)=\tfrac14(1+abC_{xy}),\qquad a,b=\pm1.
 \label{box}
\end{equation}
Alice's record is uniform at every \(R\), since each unused pair gives an unbiased sign. Let \(u\) be the uniform law on \(c\) signs, \(Q_{R,z}\) her posterior law given \(R,z\), and \(\av_z\) expectation over \(R\) given \(Z=z\). By the chain rule, \(\sum_jI(R_j:Z\mid R_{<j})=I(R:Z)\) cancels from Eq.~\eqref{IC}. Thus \(\Lambda=\sum_zP(z)(J_z-G_z)\), where
\begin{align}
 J_z&=\av_zD(Q_{R,z}\|u),\nonumber\\
 G_z&=\sum_jI(R_j:B_j\mid R_{<j},Z=z).
 \label{JG}
\end{align}
Here \(D\) denotes relative entropy. The average of \(J_z\) over \(z\) is \(I(A:Z|R)\). The gain \(G_z\) counts the information Bob's measurements add to the message.

\lead{One pair at any signal strength}
For sources of the form \eqref{box}, three statements are equivalent. (i) All one-pair protocols obey Eq.~\eqref{IC}. (ii) The coefficient of \(\varepsilon^2\) in \(\Lambda\) is nonnegative for every channel \(\mathsf T(z|R,A)=(1+\varepsilon zAg_R)/2\), \(z=\pm1\), with arbitrary real gains \(g_R\), database law and settings \(x_R,y_j\). (iii) There exists a seminorm \(r\) with
\begin{equation}
 r(e_x)\le1,\qquad r^2-\ell_y^2\ \text{convex for every }y,
 \label{cert}
\end{equation}
where \(e_x\) is a coordinate vector and \(\ell_y(v)=\langle C_y,v\rangle\) uses column \(y\) of \(C\). At zero signal \(\Lambda\) and its first derivative vanish, so (i) implies (ii). The End Matter derives (iii) from (ii). Quadratic \(r^2\) gives precisely ML. A nonquadratic measure of the signal allows larger Bell values.

To deduce (i) from (iii), fix \(z\). Set \(m=\av[A|R,z]\), \(V=me_{x_R}\), and \(M_j=\av_z[V|R_{<j}]\). These predictions satisfy \(\av_z[M_{j+1}|R_{<j}]=M_j\). A sign of mean \(t\) has entropy \(\ln2-F(t)\), where
\begin{equation}
 F(t)=\tfrac12[(1+t)\ln(1+t)+(1-t)\ln(1-t)].
 \label{entropy}
\end{equation}
Thus \(J_z=\av_zF(m)\). For \(y=y_j(z)\), Bob's predicted mean changes from \(\ell_y(M_j)\) to \(\ell_y(M_{j+1})\) upon specifying \(R_j\). His gain is the expected increase in \(F\) of this mean.

To compare the two entropies, define \(r_y^\perp=(r^2-\ell_y^2)^{1/2}\). This is a seminorm since its square is convex, even and homogeneous of degree two. For \(r(v)\le1\) form an auxiliary qubit using Pauli matrices \(\sigma_z,\sigma_x\),
\begin{equation}
 \rho_y(v)=\tfrac12[\mathbb I+\ell_y(v)\sigma_z+r_y^\perp(v)\sigma_x].
 \label{qubit}
\end{equation}
Its Bloch radius is \(r(v)\). Dephasing \(\Delta\) in the \(\sigma_z\) basis increases its von Neumann entropy \(S\) by
\begin{equation}
 S(\Delta\rho_y)-S(\rho_y)=F(r(v))-F(\ell_y(v)).
 \label{lift}
\end{equation}
This relative entropy of coherence \cite{BCP} is convex in \(v\), although \(\rho_y(v)\) is nonlinear. To verify this directly, write \(\ell=\ell_y(v)\), \(r_\perp=r_y^\perp(v)\). For \(0<t<1\),
\begin{equation*}
 w_t=\frac{t^2r_\perp^2}{1-t^2\ell^2}=\sup_{h\ge0}\{2htr_\perp-h^2(1-t^2\ell^2)\}.
\end{equation*}
Each expression in braces is convex in \(v\), since \(r_\perp\) is a seminorm, \(\ell\) is linear and \(h\ge0\). Moreover \(0\le w_t<1\). Now
\begin{equation*}
 F(x)=-\int_0^1\frac{\ln(1-t^2x^2)}{2t^2}\,dt,
\end{equation*}
as both derivatives are \(\operatorname{arctanh}x\) and both sides vanish at zero. Since \(r(v)^2=\ell^2+r_\perp^2\), Eq.~\eqref{lift} equals \(\int_0^1[-\ln(1-w_t)]\,dt/(2t^2)\). Convexity follows because \(-\ln(1-w)\) is increasing and convex. Continuity covers the boundary.

All predictions lie in the unit ball of \(r\) since \(r(V)\le|m|\). Apply Jensen to Eq.~\eqref{lift} at \(v=M_{j+1}\), conditional on \(R_{<j}\), then average. This gives
\begin{equation*}
 I(R_j:B_j|R_{<j},Z=z)\le\av_z[F(r(M_{j+1}))-F(r(M_j))].
\end{equation*}
The right side is independent of the setting. Summing over \(j\) leaves \(G_z\le\av_zF(r(V))-F(r(M_0))\le J_z\), as \(F(r(V))\le F(m)\), even for noiseless messages. Thus any violation is detectable with a weak binary signal, possibly using a different database.

Every unbiased binary ML source therefore obeys single-copy IC, as expected from its quantum realization \cite{Tsirelson}. A biased ML source can pass every second-order test and fail at fourth order (see End Matter). For several pairs we must control the entropy of a record with many outcomes.

\lead{Several pairs in arbitrary local orders}
Suppose Alice has \(k\) settings and \(|C_{xy}|\le E<1\). For each subset size \(s=1,\ldots,c\), choose \(2\le p_s<\infty\) and \(q_s=p_s/(p_s-1)\). Define
\begin{align}
 \nu_s&=\binom{c-1}{s-1},\quad t_s=k^{s/p_s}E^s,\quad \delta=(1-E)^c,\nonumber\\
 S_c&=\sum_{s=1}^c\nu_s\sqrt{p_s-1}\,t_s.
 \label{Sc}
\end{align}
Here \(\nu_s\) is the largest number of sets of \(s\) pairs that one measurement completes, \(t_s\) bounds \(\norm{Y_S}_{p_s}\) in Eq.~\eqref{tensors}, and \(\delta\) bounds Bob's density in Eq.~\eqref{density} from below. We prove a bound valid separately for every message,
\begin{equation}
 G_z\le\frac{S_c^2}{\delta}J_z.
 \label{main}
\end{equation}
Thus \(S_c\le(1-E)^{c/2}\) is a sufficient condition for up to \(c\) copies, since extra pairs may be ignored.

Fix \(j,z\). Given \(R,a\), Alice's settings \(x_i\) are fixed for every physical pair \(i\). The pairs are independent and nonsignaling, so the two records have joint law \(\prod_iP(a_i,b_i|x_i,y_i)\), each setting being fixed by that party's earlier signs. Thus, when Bob selects an unused \(i\) and a setting \(y_i\), independence and Eq.~\eqref{box} give conditional probability \((1+a_ib_iC_{x_iy_i})/2\) for his sign. Multiplying in Bob's order gives his density relative to \(u\),
\begin{equation}
 f_{R,a}(b)=\prod_{i=1}^c(1+a_ib_iC_{x_iy_i})\ge\delta.
 \label{density}
\end{equation}
In Bob's order each factor divided by two sums to one over the next sign, irrespective of Alice's order \cite{PB}.

Expand the product over nonempty sets \(S\) of pair labels. With \(\chi_S(a)=\prod_{i\in S}a_i\), define
\begin{equation}
 X_S=\chi_S(a)\bigotimes_{i\in S}e_{x_i},\qquad
 Y_S=\chi_S(b)\bigotimes_{i\in S}C_{y_i}.
 \label{tensors}
\end{equation}
Order both tensors by increasing label. Then \(f_{R,a}=1+\sum_S\langle X_S,Y_S\rangle\). Different subsets need not be orthogonal in \(L^2(u)\), whose squared norm is the mean square under \(u\). For \(C=EH\), Bob can choose \(y_2\) from \(b_1\) so a component of \(Y_{\{2\}}\) equals \(Eb_1b_2\). The constant row on both pairs gives \(E^2b_1b_2\) in \(Y_{\{1,2\}}\).

Group sets instead by the step when their last pair is measured, separately for each party. Before seeing that sign the party knows the completing sets and all their settings. Each set of size \(s\) completed at step \(t\) joins the current pair to \(s-1\) of the preceding \(t-1\) pairs.

For Alice write \(Q=Q_{R,z}\), \(V_S(R)=\av_QX_S\) and \(\vartheta_S\) for the completion step. Let \(m_t\) be the conditional mean of her next sign given the past under \(Q\). Just before completion, the conditional expectation of \(X_S\) is \(m_{\vartheta_S}\) times a known signed product of coordinate vectors, which has unit \(q\)-norm for every \(q\). Convexity of the norm and Jensen give \(\norm{V_S}_{q_s}^2\le\av_Qm_{\vartheta_S}^2\). On every path,
\begin{equation*}
 \sum_{|S|=s}m_{\vartheta_S}^2=\sum_{t=s}^c\binom{t-1}{s-1}m_t^2\le\nu_s\sum_tm_t^2.
\end{equation*}
The entropy chain rule in Alice's order gives \(D(Q\|u)=\sum_t\av_QF(m_t)\). Since \(F''(t)=1/(1-t^2)\ge1\) in the interior, \(F(m)\ge m^2/2\). Hence, averaging over \(R\) given \(z\),
\begin{equation}
 \sum_{|S|=s}\av_z\norm{V_S}_{q_s}^2\le2\nu_sJ_z.
 \label{alice}
\end{equation}

For Bob fix \(s\) and tensors \(w_S\). Denote his completion times by \(\vartheta_S^B\), his history before step \(t\) by \(\mathcal H_{t-1}\), and his next label by \(i_t\). Then
\begin{equation*}
 \Xi_t=\sum_{\substack{|S|=s\\ \vartheta_S^B=t}}\langle w_S,Y_S\rangle=b_{i_t}K_t(\mathcal H_{t-1}).
\end{equation*}
The past fixes \(K_t\). Under the uniform reference law \(u\), any unmeasured sign is unbiased given the past. Thus \(\av_u[\Xi_t|\mathcal H_{t-1}]=0\), so \(\av_u(\sum_t\Xi_t)^2=\sum_t\av_u\Xi_t^2\). A group has at most \(\binom{t-1}{s-1}\le\nu_s\) terms, so by Cauchy--Schwarz \(\Xi_t^2\) is at most \(\nu_s\) times the sum of squared terms. Each \(S\) occurs once per path and \(\norm{Y_S}_{p_s}\le k^{s/p_s}E^s=t_s\) because the norm of a product tensor factorizes, so H\"older gives
\begin{equation}
 \Bigg\|\sum_{|S|=s}\langle w_S,Y_S\rangle\Bigg\|_{L^2(u)}^2\le\nu_st_s^2\sum_{|S|=s}\norm{w_S}_{q_s}^2.
 \label{bob}
\end{equation}

Put \(M_{j,S}=\av_z[V_S|R_{<j}]\) and \(d_{j,S}=M_{j+1,S}-M_{j,S}\). Hold Bob's strategy for request \(j\) fixed. Averaging Eq.~\eqref{density} over Alice's record and the unknown entries gives Bob's density given \(R_{<j}\) and \(z\), \(f_0=1+\sum_S\langle M_{j,S},Y_S\rangle\), since \(Y_S\) depends only on his signs. After specifying \(R_j\) the density becomes \(f_1\), with \(\Delta f_j=f_1-f_0=\sum_S\langle d_{j,S},Y_S\rangle\). Both mixtures are at least \(\delta\).

For \(\phi(x)=x\ln x\), \(\phi''(x)\le1/\delta\) on this interval. Taylor's inequality gives, pointwise,
\begin{equation*}
 \phi(f_1)-\phi(f_0)\le\phi'(f_0)\Delta f_j+(\Delta f_j)^2/(2\delta).
\end{equation*}
The linear term averages to zero since \(\av_z[f_1|R_{<j}]=f_0\). As the entropy of \(uf\) is \(c\ln2-\av_u\phi(f)\), averaging the left side over \(u\) and the database gives Bob's gain \(I(R_j:B_j\mid R_{<j},Z=z)\). Thus, summing over \(j\),
\begin{equation}
 2\delta G_z\le\sum_j\av_z\norm{\Delta f_j}_{L^2(u)}^2.
 \label{chi}
\end{equation}

For the martingales \(M_{j,S}\), the uniform convexity estimate \cite{BCL} derived in the End Matter gives
\begin{equation}
 \sum_j\av_z\norm{d_{j,S}}_{q_s}^2\le(p_s-1)\av_z\norm{V_S}_{q_s}^2.
 \label{cotype}
\end{equation}
Use the triangle inequality over \(s\) for the norm \((\sum_j\av_z\norm{\cdot}_{L^2(u)}^2)^{1/2}\) in Eq.~\eqref{chi}, then Eq.~\eqref{bob} at fixed prefix with \(w_S=d_{j,S}\). Equations~\eqref{cotype} and \eqref{alice} give the second line,
\begin{align}
 \sqrt{2\delta G_z}&\le\sum_s\sqrt{\nu_s}\,t_s\left(\sum_{j,|S|=s}\av_z\norm{d_{j,S}}_{q_s}^2\right)^{1/2}\nonumber\\
 &\le S_c\sqrt{2J_z}.
 \label{chain}
\end{align}
This proves Eq.~\eqref{main}. Only Alice's predictions must be common to all requests. Bob may change his entire strategy.

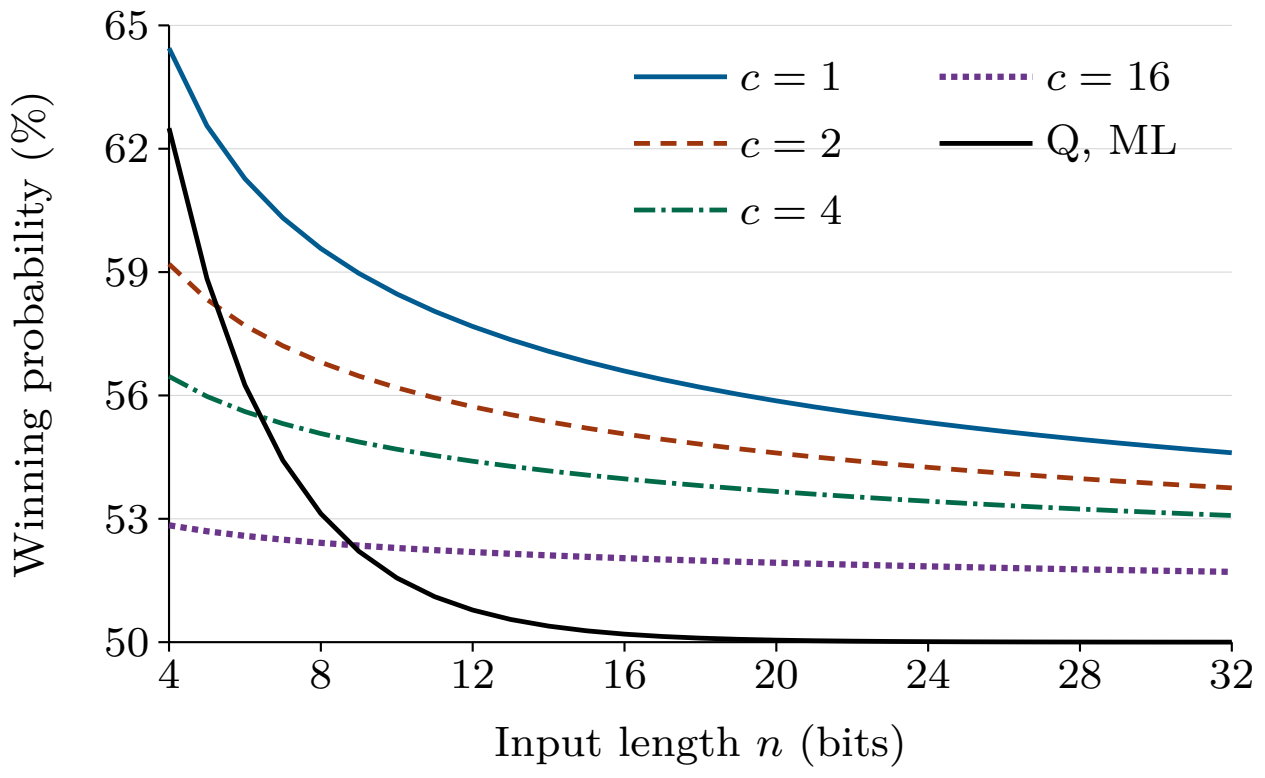
\begin{figure}[t]
\centering
\begin{tikzpicture}[x=7.1434pt,y=7.7385pt,font=\footnotesize]
 \foreach \t in {50,53,56,59,62,65}{
   \draw[black!16,line width=.2pt] (0,\t-50)--(28,\t-50);
   \draw[line width=.4pt] (0,\t-50)--(-.28,\t-50) node[left,inner sep=1.5pt] {\t};
 }
 \foreach \j in {4,8,...,32}{
   \draw[line width=.4pt] (\j-4,0)--(\j-4,-.23) node[below,inner sep=1.5pt] {\j};
 }
 \draw[line width=.4pt] (0,15)--(0,0)--(28,0);
 \draw[sea,line width=.9pt] plot coordinates {(0,14.4446) (1,12.5563) (2,11.2699) (3,10.3167) (4,9.5725) (5,8.9701) (6,8.4693) (7,8.0444) (8,7.6777) (9,7.3572) (10,7.0738) (11,6.8209) (12,6.5933) (13,6.3871) (14,6.1992) (15,6.0269) (16,5.8683) (17,5.7216) (18,5.5854) (19,5.4584) (20,5.3398) (21,5.2285) (22,5.1240) (23,5.0255) (24,4.9324) (25,4.8444) (26,4.7609) (27,4.6815) (28,4.6061)};
 \draw[fire,line width=.9pt,dash pattern=on 3pt off 2pt] plot coordinates {(0,9.1958) (1,8.3333) (2,7.6998) (3,7.2064) (4,6.8065) (5,6.4730) (6,6.1888) (7,5.9426) (8,5.7262) (9,5.5340) (10,5.3616) (11,5.2058) (12,5.0639) (13,4.9340) (14,4.8144) (15,4.7038) (16,4.6010) (17,4.5052) (18,4.4156) (19,4.3316) (20,4.2525) (21,4.1779) (22,4.1074) (23,4.0405) (24,3.9771) (25,3.9167) (26,3.8592) (27,3.8043) (28,3.7519)};
 \draw[leaf,line width=.9pt,dash pattern=on 4pt off 1.15pt on .8pt off 1.15pt] plot coordinates {(0,6.4632) (1,5.9757) (2,5.6076) (3,5.3147) (4,5.0732) (5,4.8688) (6,4.6924) (7,4.5378) (8,4.4006) (9,4.2776) (10,4.1663) (11,4.0650) (12,3.9721) (13,3.8864) (14,3.8071) (15,3.7333) (16,3.6643) (17,3.5997) (18,3.5390) (19,3.4818) (20,3.4277) (21,3.3765) (22,3.3279) (23,3.2816) (24,3.2376) (25,3.1955) (26,3.1553) (27,3.1168) (28,3.0799)};
 \draw[plum,line width=1.18pt,dash pattern=on 1.18pt off 1pt] plot coordinates {(0,2.8420) (1,2.6974) (2,2.5847) (3,2.4928) (4,2.4154) (5,2.3487) (6,2.2903) (7,2.2384) (8,2.1917) (9,2.1494) (10,2.1107) (11,2.0752) (12,2.0423) (13,2.0117) (14,1.9831) (15,1.9564) (16,1.9312) (17,1.9074) (18,1.8849) (19,1.8636) (20,1.8434) (21,1.8241) (22,1.8056) (23,1.7880) (24,1.7711) (25,1.7549) (26,1.7394) (27,1.7244) (28,1.7100)};
 \draw[black,line width=.9pt] plot coordinates {(0,12.5000) (1,8.8388) (2,6.2500) (3,4.4194) (4,3.1250) (5,2.2097) (6,1.5625) (7,1.1049) (8,0.7812) (9,0.5524) (10,0.3906) (11,0.2762) (12,0.1953) (13,0.1381) (14,0.0977) (15,0.0691) (16,0.0488) (17,0.0345) (18,0.0244) (19,0.0173) (20,0.0122) (21,0.0086) (22,0.0061) (23,0.0043) (24,0.0031) (25,0.0022) (26,0.0015) (27,0.0011) (28,0.0008)};
 \draw[sea,line width=.9pt] (12.25,13.75)--(14.7,13.75) node[right,black,inner sep=2pt] {$c=1$};
 \draw[fire,line width=.9pt,dash pattern=on 3pt off 2pt] (12.25,12.13)--(14.7,12.13) node[right,black,inner sep=2pt] {$c=2$};
 \draw[leaf,line width=.9pt,dash pattern=on 4pt off 1.15pt on .8pt off 1.15pt] (12.25,10.51)--(14.7,10.51) node[right,black,inner sep=2pt] {$c=4$};
 \draw[plum,line width=1.18pt,dash pattern=on 1.18pt off 1pt] (20.3,13.75)--(22.75,13.75) node[right,black,inner sep=2pt] {$c=16$};
 \draw[black,line width=.9pt] (20.3,12.13)--(22.75,12.13) node[right,black,inner sep=2pt] {Q, ML};
 \node[rotate=90] at (-3.6,7.5) {Winning probability (\%)};
 \node at (14,-2.5) {Input length $n$ (bits)};
\end{tikzpicture}
\caption{Attainable winning probabilities. Colored curves give lower bounds for up to \(c\) pairs. For \(c=1\) we maximize \(k^{-1/p}/\sqrt{p-1}\) in Eq.~\eqref{power}, giving \(p=\ln k+\sqrt{\ln k(\ln k-2)}\) in the plotted range. For \(c=2,4,16\), use \(p_s=ns\) and the unique root of \(S_c=(1-E)^{c/2}\). Black gives the exact quantum and ML limit. Lines join integer input lengths.}
\label{fig:game}
\end{figure}

\lead{How the Bell excess survives}
For \(C=EH\) the bias is \(E\), and either party can be the sender. Figure~\ref{fig:game} shows attainable winning probabilities. Where a curve for \(c\) pairs lies below the quantum curve, the quantum value is the better lower bound.

For one pair use \(r(v)=\norm v_q\), \(q=p/(p-1)\). The curvature estimate in the End Matter gives Eq.~\eqref{cert} if
\begin{equation}
 (p-1)k^{2/p}E^2\le1,\qquad p\ge2.
 \label{power}
\end{equation}
At \(p=2\) we recover the quantum bound. Larger \(p\) lengthens mixed predictions at fixed single-axis cost. For \(n=3\), \(p=5/2\) permits \(E=0.355>1/\sqrt8\).

At \(n=4\), \(p=4\) permits \(E=0.28\), giving \(k^2E=71.68\) against the common local and quantum bound of 64.

With several pairs set \(p_s=ns\), so \(t_s=2E^s\). In the opening game \(n=6\), \(c=2\), \(E=3/20\), giving
\begin{equation}
 S_2=2\sqrt5\,E+2\sqrt{11}\,E^2<0.821<1-E.
 \label{six}
\end{equation}
At \(n=4\) this two-pair bound stays below the quantum value (Fig.~\ref{fig:game}), so the four-bit source with \(E=0.28\) remains undecided for two pairs.

To check Table~\ref{tab:cert}, let \(L\sim\mathrm{Bin}(c-1,E/(1+E))\). Then \(\nu_sE^{s-1}=(1+E)^{c-1}P(L=s-1)\), so \(S_c=2E(1+E)^{c-1}\av\sqrt{n(1+L)-1}\). Jensen gives
\begin{equation*}
 S_c\le2E(1+E)^{c-1}\sqrt{n-1+n(c-1)E/(1+E)}.
\end{equation*}
For \(n=32\), \(c=16\), \(E=1/32\), the radical is below seven. Thus, as \((33/32)^{15}<\sqrt e\), \(S_{16}<7\sqrt e/16<3/4\le(31/32)^8\) by Bernoulli's inequality. The bias is \(2^{16}/32=2048\) times the quantum maximum.

For Eq.~\eqref{scaling} choose \(p_s=n\). The binomial theorem gives \(S_c=2\sqrt{n-1}\,E(1+2E)^{c-1}\). Take \(E=1/(4\sqrt n)\), \(c\le\sqrt n\), so \(cE\le1/4\) and \(E<1/4\). Using \(\ln(1+x)\le x\) and \(-\ln(1-E)\le E/(1-E)\) gives
\begin{equation}
 \frac{S_c}{\sqrt\delta}\le\tfrac12\exp\!\left(2cE+\frac{cE}{2(1-E)}\right)\le\tfrac12e^{2/3}<1.
 \label{root}
\end{equation}
The upper bound follows from one pair (see End Matter). At fixed \(c\), \(p_s=2\ln k\) raises the asymptotic lower bound on \(\sqrt n\,\beta_c^*(n)\) to \(1/\sqrt{2e\ln2}\).
\begin{table}[b]
\caption{Sources with \(C=EH\) certified by Eq.~\eqref{main} with \(p_s=ns\). The last column compares winning biases.}
\label{tab:cert}
\begin{ruledtabular}
\begin{tabular}{lccccr}
\(n\)&\(c\)&\(E\)&\(S_c\)&\((1-E)^{c/2}\)&\(E/\beta_{\rm Q}^{\max}\)\\
\hline
6&2&3/20&0.82007&0.85000&1.2\\
8&4&1/10&0.79142&0.81000&1.6\\
12&6&1/16&0.63297&0.82397&4\\
32&16&1/32&0.65387&0.77570&2048\\
\end{tabular}
\end{ruledtabular}
\end{table}

For a bias ratio \(\rho\ge1\), take \(E=\rho\,2^{-n/2}\) and \(p_s=n\). If \(cE\le n/16\) and \(E\le1/4\), the exponent in Eq.~\eqref{root} is at most \(8cE/3\le n/6\), so
\begin{equation}
 \frac{S_c}{\sqrt\delta}\le2\rho\sqrt n\,2^{-n/2}e^{n/6}.
 \label{ratio}
\end{equation}
For \(c=o(n2^{n/2})\), every fixed \(\rho\) eventually meets both hypotheses and the bound vanishes. Thus the optimal ratio diverges.

More explicitly, for \(n\ge16\) take either \(\rho=2\), \(c=\lfloor n2^{n/2}/32\rfloor\) or \(\rho=n/16\), \(c=\lfloor2^{n/2}\rfloor\). Both choices meet the hypotheses. The right side of Eq.~\eqref{ratio} starts at \(e^{8/3}/16\) or \(e^{8/3}/32\), respectively, and decreases since \(3/(2n)<\ln2/2-1/6\). Thus both sources pass every allowed IC test. In particular,
\begin{equation}
 \frac{\beta^*_{\lfloor2^{n/2}\rfloor}(n)}{\beta_{\rm Q}^{\max}(n)}\ge\frac n{16}\qquad(n\ge16).
 \label{linear}
\end{equation}

\lead{Robustness to local noise}
If \(P\) passes every IC test with at most \(c\) copies, so does \(P_\zeta=(1-\zeta)P+\zeta P_{\rm loc}\) for any local source \(P_{\rm loc}\), even a biased one. Each pair is replaced independently with probability \(\zeta\).

The argument of Lemmas~B2 and B3 of Ref.~\cite{PW} applies at fixed \(c\) without any contraction hypothesis. For a deterministic protocol, let \(\Omega\), independent of \(R\), specify all replacements and the deterministic responses sampled from the local model. For fixed \(\Omega\) each party simulates those responses in its own adaptive order. Alice recovers her full record from her retained signs and \(R\). Bob needs his retained signs and \(j,Z\). This simulation preserves Eq.~\eqref{IC} and uses at most \(c\) copies of \(P\) (with none, the chain rule gives equality). Since \(Z\) depends only on \(R,A\),
\begin{equation*}
 I(R,A:Z)=I(\Omega:Z)+I(R,A:Z\mid\Omega).
\end{equation*}
Revealing \(\Omega\) to Bob cannot reduce his gains, so \(\Lambda\ge\av_\Omega\Lambda_\Omega\ge0\), where \(\Lambda_\Omega\) is the margin at fixed \(\Omega\).

Flipping one party's signs reverses the bias, so \(\beta(P_{\rm loc})\ge-\beta_{\rm Q}^{\max}\). By linearity,
\begin{equation*}
 \frac{\beta(P_\zeta)}{\beta_{\rm Q}^{\max}}\ge(1-\zeta)\frac{\beta(P)}{\beta_{\rm Q}^{\max}}-\zeta.
\end{equation*}
For Eq.~\eqref{linear} this gives \((1-\zeta)n/16-\zeta\), linear in \(n\) for every fixed \(\zeta<1\). In the last row of Table~\ref{tab:cert}, even \(99\%\) local noise leaves at least \(0.01\times2048-0.99=19.49\) times the quantum bias.

\lead{What contraction can certify}
Omit constant signs, which have no fluctuations. Let \(p_x^A,p_y^B\) be the marginals and \(W_{xy}(b|a)=P(a,b|x,y)/p_x^A(a)\). The criterion of Ref.~\cite{PW} requires \(\sum_y\eta_{xy}\le1\) for each \(x\), where
\begin{equation*}
 \eta_{xy}=\sup_{q\ne p_x^A}\frac{D(W_{xy}q\|p_y^B)}{D(q\|p_x^A)}.
\end{equation*}
Standardize both signs to zero mean and unit variance. Since \(\widehat B\) is binary, \(\av[\widehat A\mid\widehat B]=D_{xy}\widehat B\), where \(D_{xy}=\av[\widehat A\widehat B]\) [Eq.~\eqref{Dnorm}]. Hence
\begin{equation*}
 q_\varepsilon=p_x^A(1+\varepsilon\widehat A)\ \Longrightarrow\ W_{xy}q_\varepsilon=p_y^B(1+\varepsilon D_{xy}\widehat B).
\end{equation*}
To second order the input and output divergences are \(\varepsilon^2/2\) and \(\varepsilon^2D_{xy}^2/2\). Thus \(\eta_{xy}\ge D_{xy}^2\) and \(\sum_yD_{xy}^2\le1\). Give Bob orthonormal vectors and Alice the rows of \(D\), extended to unit length in extra orthogonal directions. This gives the ML covariance matrix (see End Matter). Mixtures with local sources remain in ML by convexity of \(Q_1\) \cite{NPA}.

For unbiased signs with \(C=EH\), a mean \(t\) gives \(\pm Et\). Thus \(\eta_{xy}=\sup_{0<|t|\le1}F(Et)/F(t)=E^2\) by the positive even series for \(F\) and the limit at zero. The test stops at the quantum bound \(kE^2=1\).

\lead{Discussion}
For unbiased binary outcomes, every source violating single-copy IC can do so at arbitrarily weak signal strength. Yet for any fixed copy limit, IC permits arbitrarily large relative violations of quantum Bell bounds. Even for \(\lfloor2^{n/2}\rfloor\) pairs the bias ratio grows at least linearly [Eq.~\eqref{linear}].

This ratio compares advantages over chance, since \(\beta=2(P_{\rm win}-1/2)\). Both optimal winning probabilities approach \(1/2\) by the one-copy upper bound in Eq.~\eqref{scaling}, valid for all \(c\). For \(c\le\sqrt n\), the largest advantage IC allows falls as \(1/\sqrt n\) while the quantum advantage falls exponentially.

Imagine collecting a large ensemble of the six-bit pairs. No local model reproduces the detector count fluctuations across all settings. Yet two pairs respect IC for every one-way message. In the regime of Eq.~\eqref{scaling}, \(E^s\) offsets the growing number of subsets of \(s\) pairs.

At any fixed copy limit, IC and ML are incomparable given enough settings. Biases can carry information absent from normalized covariances. A nonquadratic norm can certify IC when no covariance matrix realizes the correlators.

Can a \emph{fixed} source outside ML pass every finite adaptive IC test? Our density bound \((1-E)^c\) vanishes as \(c\to\infty\) for fixed \(E>0\), leaving unlimited reuse open.

\par\smallskip
\noindent\textit{AI Use Disclosure.}---Claude (Fable~5.2) and ChatGPT (GPT-6.3~Astra) assisted with the mathematical review, numerical checks, and editing the manuscript. ChatGPT also assisted with the adaptive bound. At the authors' request, Codex (GPT-6) checked the bound by a second derivation and helped prepare this revision and its figure.

\onecolumngrid
\section*{End Matter}
\twocolumngrid
\lead{From weak signals to a seminorm}
For condition (ii) the channel is
\begin{equation}
 \mathsf T(z|R,A)=\tfrac12(1+\varepsilon zAg_R),\qquad z=\pm1,
 \label{weak}
\end{equation}
with \(|\varepsilon|\max_R|g_R|\le1\). Since \(A\) is unbiased, \(P(z|R)=1/2\), so \(R\) retains its prior and \(\av[A|R,z]=z\varepsilon g_R\). Put \(W=g_Re_{x_R}\), \(U_j=\av[W|R_{<j}]\), and \(d_j=U_{j+1}-U_j\). Bob's two predicted means are \(z\varepsilon\ell_{y_j}(U_j)\) and \(z\varepsilon\ell_{y_j}(U_{j+1})\). Expanding \(F(t)=t^2/2+O(t^4)\) in Eq.~\eqref{JG} gives
\begin{align}
 \Lambda&=\tfrac12\varepsilon^2\Phi+O(\varepsilon^4),\nonumber\\
 \Phi&=\av\norm W_2^2-\sum_j\av\,\ell_{y_j}(d_j)^2.
 \label{weakcost}
\end{align}
Indeed, \(\av[\ell_{y_j}(U_j)\ell_{y_j}(d_j)]=0\) since \(\av[d_j|R_{<j}]=0\).

Assume \(\Phi\ge0\) for every such test. Regard the prefixes as a finite probability tree. Leaves carry arbitrary signed multiples of coordinate vectors, and each node carries the conditional mean of its leaves. Any such tree is realized by recording successive child labels in \(R\), padding shorter branches with constants. Even a separate setting \(y\) at each node is allowed in the cost. Replace each level by a block of entries, one per setting in a fixed order. At a node labeled \(y\), only entry \(y\) records the child. All other entries are constant and give zero increments. Bob's schedule is fixed throughout and he never learns the prefix.

Let \(\mathcal R(v)\) be the infimum of \(\Phi\) over these trees with root \(v\). Scaling all leaves shows that \(\mathcal R\) is even and homogeneous of degree two. A single split to \(\operatorname{sgn}(v_x)\norm v_1e_x\) with probabilities \(|v_x|/\norm v_1\) gives \(0\le\mathcal R(v)\le\norm v_1^2\) for \(v\ne0\), and \(\mathcal R(0)=0\). For \(v=\sum_i\pi_iv_i\), attach trees of cost at most \(\mathcal R(v_i)+\xi\) to a first split labeled \(y\). This split subtracts \(\sum_i\pi_i\ell_y(v_i-v)^2=\sum_i\pi_i\ell_y(v_i)^2-\ell_y(v)^2\). Letting \(\xi\downarrow0\) gives
\begin{equation}
 \mathcal R(v)-\ell_y(v)^2\le\sum_i\pi_i[\mathcal R(v_i)-\ell_y(v_i)^2].
 \label{prepend}
\end{equation}
Thus \(\mathcal R\) is convex. The square root of any even, convex function homogeneous of degree two is a seminorm, since its unit sublevel set is convex, symmetric and absorbing. Hence \(r=\sqrt{\mathcal R}\) obeys Eq.~\eqref{cert}, including \(r(e_x)\le1\).

\lead{Curvature for both copy bounds}
We derive the vector case of uniform convexity \cite{BCL}. Set \(g(v)=\norm v_q^2\) for \(1<q\le2\) and \(g_\lambda=g(x)\) with \(x=v+\lambda h\). Differentiating \((\sum_i|x_i|^q)^{2/q}\) twice and dropping the nonnegative term from the outer second derivative gives
\begin{equation}
 \tfrac12g_\lambda''\ge(q-1)\norm x_q^{2-q}\sum_i|x_i|^{q-2}h_i^2\ge(q-1)g(h).
 \label{curv}
\end{equation}
For the last step, split \(|h_i|^q\) into factors \((|x_i|^{q-2}h_i^2)^{q/2}\) and \(|x_i|^{q(2-q)/2}\), then apply H\"older or take equality for \(q=2\). Omit identically zero coordinates. The first derivative is continuous across isolated zeros, so integration along the line gives
\begin{equation*}
 g(v+h)\ge g(v)+\nabla g(v)\cdot h+(q-1)g(h).
\end{equation*}
For \(v=M_{j,S}\), \(h=d_{j,S}\), \(q=q_s\), the linear term has zero conditional mean. Telescoping gives
\begin{equation*}
 (q_s-1)\sum_j\av_zg(d_{j,S})\le\av_zg(V_S)-g(M_{0,S}),
\end{equation*}
which proves Eq.~\eqref{cotype}. For one pair, H\"older gives \(\ell_y(h)^2\le E^2k^{2/p}g(h)\). Under Eq.~\eqref{power} this is at most \((q-1)g(h)\). Subtracting \(\ell_y^2\) therefore preserves convexity by Eq.~\eqref{curv}, and \(g(e_x)=1\).

\lead{Covariances and the quantum bound}
For unbiased signs, ML means that \(C\) has a joint covariance completion with unit diagonal \cite{NW}. A positive semidefinite completion is a Gram matrix, hence gives unit vectors \(u_x,v_y\) with \(C_{xy}=u_x\cdot v_y\). Conversely these vectors generate joint Gaussian fluctuations by projection of a standard Gaussian. Equivalently, \(G_{xx}=1\), \(G\succeq C_yC_y^{\mathsf T}\) for Alice's Gram matrix \(G\). Indeed, \(|\ell_y(v)|\le\norm{\sum_xv_xu_x}_2\) gives a linear functional of norm at most one on their span. Its representing vector can be extended to unit length orthogonally. These are precisely the conditions of Eq.~\eqref{cert} for \(r^2(v)=v^{\mathsf T}Gv\), since one may raise the diagonal to one.

For biased signs, normalizing the fluctuations gives the same test on \(D\) in Eq.~\eqref{Dnorm}. Constant signs contribute only their means. Appending the means to the vectors scaled by the local standard deviations gives a unit-vector model for \(C\). Quantum correlators also admit one. Apply each binary observable to a purification, take real inner products and extend vectors of norm below one in orthogonal directions. Conversely, choose traceless anticommuting Pauli strings \(\Gamma_i=\sigma_z^{\otimes(i-1)}\otimes\sigma_x\otimes\mathbb I^{\otimes(d-i)}\) for \(d\) vector coordinates. Then \((u\cdot\Gamma)^2=\mathbb I\) for unit \(u\). On \(d\) Bell pairs, observables \(u_x\cdot\Gamma\) and \((v_y\cdot\Gamma)^{\mathsf T}\) have correlation \(2^{-d}\operatorname{tr}[(u_x\cdot\Gamma)(v_y\cdot\Gamma)]=u_x\cdot v_y\) \cite{Tsirelson}.

\lead{The game and its upper bound}
For even \(n\) Alice can output \(f(x)=(-1)^{x_1x_2+\cdots+x_{n-1}x_n}\) \cite{Rothaus}. Each bit pair contributes \(\sum_{a,b=0}^1(-1)^{ab+au+bv}=2(-1)^{uv}\) to the factored Walsh transform \(H^{\mathsf T}f\). Bob outputs \((H^{\mathsf T}f)_y/\sqrt k=\pm1\), giving \(\beta=1/\sqrt k\).

The \(c\)-copy constraint includes every one-copy test. We symmetrize only in the single-copy set. For a fixed one-copy protocol the source enters the input law of \(\mathsf T\) and each channel from the database to \((Z,B_j)\) linearly. Mutual information is concave in the input law and convex in the channel. Thus \(\Lambda\) is concave in the source, and the one-copy set is convex and invariant under local relabelings.

Share uniform independent \(n\)-bit strings \(x',y'\). Use inputs \(x\oplus x',y\oplus y'\) and multiply the outputs by \((-1)^{x\cdot y'+x'\cdot y'}\) and \((-1)^{x'\cdot y}\), respectively. Then \(H_{xy}\) times the product has mean \(H_{x\oplus x',y\oplus y'}C_{x\oplus x',y\oplus y'}\) at fixed shifts. Averaging gives \(\beta\) for each \(x,y\). A shared random sign makes both outputs unbiased. Hence \(C=\beta H\) passes single-copy IC.

With uniform \(R=x\), \(x_R=x\), \(g_R=1\), and \(y_j\) selecting bit \(j\) \cite{AS}, each projection in Eq.~\eqref{weakcost} jumps from zero to \(\pm\beta\), giving \(n\beta^2\le1\). We sharpen this by using all four parities of the first two bits.

Set \(\tau=\beta^2\). Group rows by their first two bits \(i\), and let \(\bar e_i\) average the axes \(e_x\) in group \(i\). Starting at \(\bar e_i\), reveal the remaining \(n-2\) bits successively. At each split the projection on the corresponding column jumps from zero to \(\pm\beta\). By Eq.~\eqref{cert} the average of \(r^2\) increases by at least \(\tau\). Thus \(r(\bar e_i)^2\le\kappa=1-(n-2)\tau\).

Put \(\tilde r(v)=r(\sum_{i=1}^4v_i\bar e_i)\). With standard axes \(\hat e_i\) and \(\omega=(1,1,1,-1)^{\mathsf T}\), the vectors \(\omega^{(i)}=\omega-2\omega_i\hat e_i\) are, up to order and sign, the columns of \(H\) for \(n=2\). The corresponding projections on this space are \(\pm\beta\langle\omega^{(i)},v\rangle\). Hence \(\tilde r_i(v)=[\tilde r(v)^2-\tau\langle\omega^{(i)},v\rangle^2]^{1/2}\) is a seminorm. Write \(\psi=\tilde r(\omega)^2\). For \(\theta>0\), \(v_i'=\omega+\theta\omega_i\hat e_i\) satisfies
\begin{equation*}
 \tilde r_i(v_i')\le \tilde r_i(\omega)+\theta \tilde r_i(\hat e_i)\le\sqrt{\psi-4\tau}+\theta\sqrt{\kappa-\tau}.
\end{equation*}
Since \(\langle\omega^{(i)},v_i'\rangle=2-\theta\) and the average of the \(v_i'\) is \((1+\theta/4)\omega\), convexity of \(\tilde r^2\) gives
\begin{equation}
 (1+\theta/4)^2\psi\le\tau(2-\theta)^2+\big(\sqrt{\psi-4\tau}+\theta\sqrt{\kappa-\tau}\big)^2.
 \label{nplus2}
\end{equation}
The two sides agree at \(\theta=0\). Comparing their right derivatives gives \(\psi+8\tau\le4\sqrt{(\psi-4\tau)(\kappa-\tau)}\). Completing the square yields \((\sqrt{\psi-4\tau}-2\sqrt{\kappa-\tau})^2+16\tau\le4\kappa\), hence \((n+2)\tau\le1\).

\lead{Larger numbers of copies}
For \(p_s=2\ln k\), \(S_c=\sqrt{e(2\ln k-1)}E(1+\sqrt e\,E)^{c-1}\). If \(E=E_0/\sqrt n\) with fixed \(E_0>0\) and \(c=o(\sqrt n)\), then \(S_c/\sqrt\delta\to E_0\sqrt{2e\ln2}\). Taking all \(E_0<1/\sqrt{2e\ln2}\) proves the stated bound on the limit inferior of \(\sqrt n\,\beta_c^*(n)\).

For \(p_s=2s\ln k\), \(t_s=\sqrt e\,E^s\). Bounding \(\sqrt{p_s-1}\) by \(\sqrt{2s\ln k}\) and applying Jensen to \(\sqrt{1+L}\) with the binomial law used for Table~\ref{tab:cert} gives
\begin{equation}
 S_c\le\sqrt{2e\ln k}\,E(1+E)^{c-1}\sqrt{1+\frac{(c-1)E}{1+E}}.
 \label{many}
\end{equation}
For fixed \(0<\alpha<1/2\), take \(E=k^{-\alpha}\) and \(c=\lfloor c_0 k^\alpha\ln k\rfloor\), \(0<c_0<2\alpha/3\). Then \(cE^2=o(1)\) and \(\ln(S_c/\sqrt\delta)\le(-\alpha+3c_0/2)\ln k+O(\ln\ln k)\). The bias ratio \(k^{1/2-\alpha}\) diverges even in this regime.

\lead{Where local biases enter}
With local means \(\bar A_x,\bar B_y\), define
\begin{equation}
 D_{xy}=\frac{C_{xy}-\bar A_x\bar B_y}{\sqrt{(1-\bar A_x^2)(1-\bar B_y^2)}}.
 \label{Dnorm}
\end{equation}
For nonconstant signs standardize to zero mean and unit variance, writing \(\widehat A,\widehat B\). In Eq.~\eqref{JG} the cost is now \(J_z=\av_zD(Q_{R,z}\|P_{A|R})\), using the actual prior. For a positive law \(\mu\), set \(\mathsf T(z|R,A)=\mu_z[1+\varepsilon w_{R,A}(z)]\), where \(\sum_z\mu_zw_{R,A}(z)=0\). Binary \(A\) gives \(w_{R,A}(z)=c_z(R)+g_z(R)\widehat A\). By Bayes' rule,
\begin{equation}
 \av[\widehat B|R,z]=\frac{\varepsilon\,g_z(R)D_{x_Ry}}{1+\varepsilon\,c_z(R)}.
 \label{bayes}
\end{equation}
For a standardized sign \(X\), shifting its mean by \(h\) multiplies its law by \(1+hX\), costing \(h^2/2+O(h^3)\) in relative entropy. Alice's shift is \(\varepsilon g_z(R)+O(\varepsilon^2)\). Bob's two prefix means follow by averaging Eq.~\eqref{bayes}. His gain to second order is half the expected squared difference of these means, by the same expansion. Posterior weights change by \(O(\varepsilon)\), affecting these means only at \(O(\varepsilon^2)\). Thus the quadratic coefficient is \(\sum_z\mu_z\Phi_z/2\), with Eq.~\eqref{weakcost} evaluated at \(g_R=g_z(R)\), \(C=D\), \(y_j=y_j(z)\) \cite{PB}.

For the biased example \cite{GM}, the averages are \(\bar A_0=\bar A_1=3/5\), \(\bar B_0=1/2\), \(\bar B_1=0\), and
\begin{equation}
 C=\begin{pmatrix}9/10&2/5\\9/10&-2/5\end{pmatrix}.
 \label{biasedC}
\end{equation}
Equation~\eqref{Dnorm} gives \(D=\frac12\big(\begin{smallmatrix}\sqrt3&1\\\sqrt3&-1\end{smallmatrix}\big)\). Its unit rows and Bob's coordinate axes realize ML. With these rows \(u_x\), \(r(v)=\norm{\sum_xv_xu_x}_2\) satisfies Eq.~\eqref{cert} for \(D\), so every \(\Phi_z\ge0\).

Take two independent uniform bits, \(x=R_0\oplus R_1\), \(y=j\), and send \((-1)^{R_0}A\) through a binary channel of reliability \(\lambda\), with flip probability \((1-\lambda)/2\). Alice's transmitted sign is unbiased and the information cost is \(F(\lambda)\). For either setting \(\av[A|B=b,x,y]=(\bar A_x+bC_{xy})/(1+b\bar B_y)\). Conditioning on \(B_0=+1,-1\) gives Alice's conditional means \(1,-3/5\) with probabilities \(3/4,1/4\). Bob's first gain is thus \(3F(\lambda)/4+F(3\lambda/5)/4\). For the second request, fix \(R_0\) and \(B_1\). As \(R_1\) varies, the predicted message mean has magnitudes \(\lambda,\lambda/5\) with equal probabilities and a common sign. The gain is \([F(\lambda)+F(\lambda/5)]/2-F(3\lambda/5)\). Thus
\begin{align}
 \Lambda&=-\tfrac14F(\lambda)+\tfrac34F(3\lambda/5)-\tfrac12F(\lambda/5)\nonumber\\
 &=-8\lambda^4/625+O(\lambda^6).
 \label{fourth}
\end{align}
Quadratic terms cancel. Since \(F(t)=\sum_{j\ge1}t^{2j}/[2j(2j-1)]\) and \(3(3/5)^{2j}<1\) for \(j\ge2\), all higher coefficients are negative. Thus the noiseless violation \cite{GM} persists for \(0<\lambda\le1\).

\end{document}